%% file: sample702.tex
\documentclass[amsmath,trackchanges,twocolumn]{aastex702}

\usepackage[encapsulated]{CJK}
\usepackage{amsmath}
\usepackage{amssymb}

\newcommand{\XL}[1]{#1}
\newcommand{\YL}[1]{#1}
\newcommand{\YZ}[1]{#1}

\begin{document}

\title{RomanXYZ II: The discovery of a $z\sim1$ LRD from the Roman Space Telescope Commissioning Data}

\input{authors}

\begin{abstract}

We report the discovery of a little red dot (LRD) at $z=1.0305$, RomanXYZ-J269-LRD1, from the first commissioning data release of the Nancy Grace Roman Space Telescope. Identified through a pilot search of broad-line candidates from Roman grism data in a $0.97$~deg$^2$area within the EDF-N field, RomanXYZ-J269-LRD1 exhibits all three defining observational characteristics of LRDs: a V-shaped rest-frame UV--optical spectral energy distribution (SED), a broad H$\alpha$ emission line with an intrinsic FWHM of $2917\pm62$~km~s$^{-1}$, and unresolved morphology in all seven Roman/WFI filters.
Its broad H$\alpha$ luminosity and optical continuum luminosity are broadly consistent with those previous identified at both lower and higher redshifts. 
Its optical-to-near-IR continuum has a characteristic pseudo-blackbody temperature of $2948\pm102$~K.  We estimate a conservative lower limit on the LRD number density of $8.4\times10^{-8}$~cMpc$^{-3}$ over $0.59<z<1.86$, which follows evolutionary trends based on local and high-redshift detections. We predict that the Roman High Latitude Wide Area Survey will identify hundreds to thousands of LRDs with broad line spectroscopic redshifts. Our discovery demonstrates Roman's potential to bridge the observational gap between the abundant high-redshift LRD population and their rare local counterparts, enabling statistical studies of their cosmic evolution.

\end{abstract}

\keywords{\uat{Galaxies}{573} --- \uat{Cosmology}{343} --- \uat{Active galactic nuclei}{16}}


\input{maintext}

\begin{acknowledgments}


We thank the Roman mission team for their efforts in the development, launch, and commissioning of the observatory and for making these early observations available to the scientific community.

Y.Z., E.E., C.N.A.W., and Z.M.\ acknowledge support from the NIRCam Science Team contract to the University of Arizona, NAS5-02105. Y.Z.\ is also supported by JWST Program \#6434. T.E., F.H.-P., E.K., Y.-H.H., E.M., and J.X.\ are supported by NASA Roman WFS 22-ROMAN22-0016. LCK acknowledges the support of a Royal Society University Research Fellowship (grant number URF$\backslash$R1$\backslash$251793). AJB acknowledges funding from the ``FirstGalaxies'' Advanced Grant from the European Research Council (ERC) under the European Union's Horizon 2020 research and innovation program (Grant agreement No.~789056).

This work is based in part on observations with the NASA Nancy Grace Roman Space Telescope, supported by NASA's Science Mission Directorate. The observations are associated with \YZ{Commissioning Programs 1012, 1013, 1015, 1028, 1033, 1034, 1042, and 1096}, and were retrieved from the Mikulski Archive for Space Telescopes (MAST). The Space Telescope Science Institute (STScI) is operated by the Association of Universities for Research in Astronomy, Inc., under NASA contract NAS5-26555 for Roman.

This work uses Subaru/Hyper Suprime-Cam (HSC) observations.

This work has made use of data from the European Space Agency (ESA) mission Euclid (\url{https://www.cosmos.esa.int/euclid}), processed by the Euclid Consortium (\url{https://www.euclid-ec.org/}).

This work makes use of WISE and NEOWISE data products. WISE is a joint project of the University of California, Los Angeles, and JPL/Caltech, while NEOWISE is a project of JPL/Caltech. Both projects are funded by NASA.

This work is based in part on archival observations with the Spitzer Space Telescope, operated by JPL/Caltech under contract with NASA, and observations with AKARI, a JAXA project with the participation of ESA.

We acknowledge the use of stellar catalog data from the ESA Gaia mission, processed by the Gaia Data Processing and Analysis Consortium (DPAC). DPAC is supported by national institutions, particularly those participating in the Gaia Multilateral Agreement.

This work uses spectroscopic data products from SPHEREx (Spectro-Photometer for the History of the Universe, Epoch of Reionization and Ices Explorer), a joint JPL and Caltech project funded by NASA.

This research makes use of the NASA/IPAC Infrared Science Archive (IRSA), operated by Caltech with funding from NASA.

We acknowledge the use of Claude Fable 5.2 (Anthropic) for language editing and OpenAI Codex for assistance in developing plotting code. All AI-assisted outputs were reviewed and verified by the authors, who take full responsibility for the scientific content of this work.

We respectfully acknowledge the University of Arizona is on the land and territories of Indigenous peoples. Today, Arizona is home to 22 federally recognized tribes, with Tucson being home to the O'odham and the Yaqui. The university strives to build sustainable relationships with sovereign Native Nations and Indigenous communities through education offerings, partnerships, and community service.

\end{acknowledgments}





%
\facilities{Subaru/HSC, Euclid, Roman/WFI, WISE, Spitzer/IRAC, AKARI/IRC, Gaia, CFHT/MegaCam, Pan-STARRS (grizy) and SPHEREx}

\software{astropy \citep{2013A&A...558A..33A,2018AJ....156..123A,2022ApJ...935..167A},  
          }




\bibliography{sample702}{}
\bibliographystyle{aasjournalv7.1}



\end{document}

%% file: authors.tex
\author[0000-0003-4247-0169]{Yichen Liu (\begin{CJK}{UTF8}{gbsn}\upshape刘亦辰\end{CJK})}
\affiliation{Steward Observatory, University of Arizona, 933 North Cherry Avenue, Tucson, AZ 85721, USA}
\email[show]{yichenliu@arizona.edu}

\author[0000-0003-3307-7525]{Yongda Zhu}
\affiliation{Steward Observatory, University of Arizona, 933 North Cherry Avenue, Tucson, AZ 85721, USA}
\email[]{yongdaz@arizona.edu}

\author[0000-0001-6052-4234]{Xiaojing Lin}
\affiliation{Department of Astronomy, School of Science, Westlake University, Hangzhou, Zhejiang 310030, P. R. China}
\email{xiaojinglin.astro@gmail.com}

\author[0000-0003-3310-0131]{Xiaohui Fan}
\affiliation{Steward Observatory, University of Arizona, 933 North Cherry Avenue, Tucson, AZ 85721, USA}
\email{xfan@arizona.edu}

\author[0000-0002-1620-0897]{Fuyan Bian}
\affiliation{European Southern Observatory, Alonso de C\'ordova 3107, Casilla 19001, Vitacura, Santiago 19, Chile}
\email{fbian@eso.org}

\author[0000-0002-4622-6617]{Fengwu Sun}
\affiliation{Department of Astronomy, School of Science, Westlake University, Hangzhou, Zhejiang 310030, P. R. China}
\email{sunfengwu@westlake.edu.cn}

\author[0000-0001-8467-6478]{Zheng Cai}
\affiliation{Department of Astronomy, Tsinghua University, Beijing 100084, P. R. China}
\email{zcai@tsinghua.edu.cn}

\author[0000-0002-5367-8021]{Minghao Yue}
\affiliation{Steward Observatory, University of Arizona, 933 North Cherry Avenue, Tucson, AZ 85721, USA}
\email{yuemh@arizona.edu}

\author[0000-0003-4651-8510]{Jiani Ding}
\affiliation{Steward Observatory, University of Arizona, 933 North Cherry Avenue, Tucson, AZ 85721, USA}
\email{jianiding@arizona.edu}

\author[0000-0002-1574-2045]{Junyu Zhang}
\affiliation{Steward Observatory, University of Arizona, 933 North Cherry Avenue, Tucson, AZ 85721, USA}
\email{junyuzhang@arizona.edu}

\author[0000-0001-6561-9443]{Yang Sun}
\affiliation{Steward Observatory, University of Arizona, 933 North Cherry Avenue, Tucson, AZ 85721, USA}
\email{sunyang@arizona.edu}

\author[0009-0003-5402-4809]{Zheng Ma}
\affiliation{Steward Observatory, University of Arizona, 933 North Cherry Avenue, Tucson, AZ 85721, USA}
\email{mazh@arizona.edu}

\author[0009-0006-2158-9784]{Katherine Panebianco}
\affiliation{Steward Observatory, University of Arizona, 933 North Cherry Avenue, Tucson, AZ 85721, USA}
\email{kpanebianco@arizona.edu}


\author[0009-0003-7532-3197]{Arshia Akhtarkavan}
\affiliation{Steward Observatory, University of Arizona, 933 North Cherry Avenue, Tucson, AZ 85721, USA}
\email{aakhtarkavan@arizona.edu}

\author[0000-0003-2344-263X]{George D. Becker}
\affiliation{Department of Physics and Astronomy, University of California, Riverside, CA 92521, USA}
\email{george.becker@ucr.edu}


\author[0000-0002-8651-9879]{Andrew J. Bunker}
\affiliation{Department of Physics, University of Oxford, Denys Wilkinson Building, Keble Road, Oxford, OX1 3RH, UK}
\email{andy.bunker@physics.ox.ac.uk}


\author[0000-0002-6184-9097]{Jaclyn B. Champagne}
\affiliation{Space Telescope Science Institute, 3700 San Martin Drive, Baltimore, MD 21218, USA}
\email{jchampagne@stsci.edu}


\author[0000-0003-1344-9475]{Eiichi Egami}
\affiliation{Steward Observatory, University of Arizona, 933 North Cherry Avenue, Tucson, AZ 85721, USA}
\email{egami@arizona.edu}

\author[0000-0002-1894-3301]{Tim Eifler}
\affiliation{Steward Observatory, University of Arizona, 933 North Cherry Avenue, Tucson, AZ 85721, USA}
\email{timeifler@arizona.edu}

\author[0009-0008-1839-2969]{Fabian Hervas-Peters}
\affiliation{Steward Observatory, University of Arizona, 933 North Cherry Avenue, Tucson, AZ 85721, USA}
\email{fhervaspeters@arizona.edu}

\author[0000-0002-4982-0208]{Yu-Hsiu Huang}
\affiliation{Steward Observatory, University of Arizona, 933 North Cherry Avenue, Tucson, AZ 85721, USA}
\email{yhhuang@arizona.edu}

\author[0000-0001-7673-2257]{Zhiyuan Ji}
\affiliation{Steward Observatory, University of Arizona, 933 North Cherry Avenue, Tucson, AZ 85721, USA}
\email{zhiyuanji@arizona.edu}

\author[0000-0002-5768-738X]{Xiangyu Jin}
\affiliation{Department of Astronomy, University of Michigan, 1085 South University Avenue, Ann Arbor, MI 48109, USA}
\email{jxiangyu@umich.edu}

\author[0000-0001-5211-1958]{Laura C. Keating}
\affiliation{Institute for Astronomy, University of Edinburgh, Royal Observatory, Edinburgh, EH9 3HJ, UK}
\email{laura.keating@ed.ac.uk}

\author[0000-0001-8356-2014]{Elisabeth Krause}
\affiliation{Steward Observatory, University of Arizona, 933 North Cherry Avenue, Tucson, AZ 85721, USA}
\affiliation{Department of Physics, University of Arizona, 1118 East Fourth Street, Tucson, AZ 85721, USA}
\email{krausee@arizona.edu}

\author[0000-0002-2725-302X]{Yongming Liang}
\affiliation{National Astronomical Observatory of Japan, 2-21-1 Osawa, Mitaka, Tokyo 181-8588, Japan}
\affiliation{Institute for Cosmic Ray Research, The University of Tokyo, 5-1-5 Kashiwanoha, Kashiwa, Chiba 277-8582, Japan}
\email{yongming.liang@nao.ac.jp}

\author[0000-0002-6221-1829]{Jianwei Lyu}
\affiliation{School of Astronomy and Space Science, Nanjing University, Nanjing 210093, People’s Republic of China}
\affiliation{Key Laboratory of Modern Astronomy and Astrophysics, Nanjing University, Ministry of Education, Nanjing 210093, People’s Republic of China}
\email{jianwei@nju.edu.cn}

\author[0009-0002-7190-9775]{Emily Macbeth}
\affiliation{Steward Observatory, University of Arizona, 933 North Cherry Avenue, Tucson, AZ 85721, USA}
\email{macbeth@arizona.edu}

\author[0000-0002-9226-5350]{Sangeeta Malhotra}
\affiliation{Astrophysics Science Division, Goddard Space Flight Center, Greenbelt, MD 20771, USA}
\email{sangeeta.malhotra@nasa.gov}

\author[0000-0001-8317-2788]{Shude Mao}
\affiliation{Department of Astronomy, School of Science, Westlake University, Hangzhou, Zhejiang 310030, P. R. China}
\email{shude.mao@westlake.edu.cn}

\author[0000-0003-4924-5941]{Maria Pudoka}
\affiliation{Steward Observatory, University of Arizona, 933 North Cherry Avenue, Tucson, AZ 85721, USA}
\email{pudoka@arizona.edu}

\author[0000-0001-8630-2031]{D\'avid Pusk\'as}
\affiliation{Steward Observatory, University of Arizona, 933 North Cherry Avenue, Tucson, AZ 85721, USA}
\email{dpuskas@arizona.edu}

\author[0000-0002-1501-454X]{James E. Rhoads}
\affiliation{Astrophysics Science Division, Goddard Space Flight Center, Greenbelt, MD 20771, USA}
\email{james.e.rhoads@nasa.gov}



\author[0000-0002-5104-8245]{Pierluigi Rinaldi}
\affiliation{Department of Astronomy, The University of Texas at Austin, Austin, TX 78712, USA}
\affiliation{Cosmic Frontier Center, The University of Texas at Austin, Austin, TX 78712, USA}
\email{prinaldi@utexas.edu}

\author[0009-0000-5273-7870]{Tristen Shields}
\affiliation{Department of Astronomy, Yale University, 219 Prospect Street, New Haven, CT 06520, USA}
\affiliation{Steward Observatory, University of Arizona, 933 North Cherry Avenue, Tucson, AZ 85721, USA}
\email{tristen.shields@yale.edu}


\author[0000-0003-0747-1780]{Wei Leong Tee}
\affiliation{Department of Astronomy and Astrophysics, The Pennsylvania State University, 525 Davey Lab, University Park, PA 16802, USA}
\email{wmt5159@psu.edu}

\author[0000-0002-7633-431X]{Feige Wang}
\affiliation{Department of Astronomy, University of Michigan, 1085 South University Avenue, Ann Arbor, MI 48109, USA}
\email{fgwang@umich.edu}

\author[0000-0001-9262-9997]{Christopher N. A. Willmer}
\affiliation{Steward Observatory, University of Arizona, 933 North Cherry Avenue, Tucson, AZ 85721, USA}
\email{cnaw@as.arizona.edu}

\author[0000-0003-0111-8249]{Yunjing Wu}
\altaffiliation{Kavli IPMU Special Postdoctoral Fellow}
\affiliation{Kavli Institute for the Physics and Mathematics of the Universe (WPI), The University of Tokyo Institutes for Advanced Study, The University of Tokyo, Kashiwa, Chiba 277-8583, Japan}
\affiliation{Center for Data-Driven Discovery, Kavli IPMU (WPI), UTIAS, The University of Tokyo, Kashiwa, Chiba 277-8583, Japan}
\email{yunjing.wu@ipmu.jp}

\author[0000-0003-0871-8941]{Jiachuan Xu}
\affiliation{Department of Physics, Northeastern University, Boston, MA 02115, USA}
\email{jiac.xu@northeastern.edu}

\author[0000-0001-5287-4242]{Jinyi Yang}
\affiliation{Department of Astronomy, University of Michigan, 1085 South University Avenue, Ann Arbor, MI 48109, USA}
\email{jyyangas@umich.edu}



%% file: maintext.tex
\section{Introduction}

Little Red Dots (LRDs) are a newly identified population of compact active galactic nuclei (AGNs) discovered by \YZ{James} Webb Space Telescope (JWST) at $z > 4$ \citep[e.g.][]{labbe25, Matthee24, lin24}. They are characterized by a distinctive V-shaped spectral energy distribution (SED) with a blue rest-frame UV continuum combined with a rising red rest-frame optical continuum, broad Balmer emission lines with full-width at half-maximum (FWHM) typically exceeding $1000\ \mathrm{km\ s^{-1}}$, and unresolved or marginally resolved compact morphologies \citep[e.g.][]{Greene24, Kocevski25, zhang26}. 
Their broad emission lines and compact morphology are consistent with AGN origin, yet their unique SED and weak hot dust and X-ray emission are difficult to accommodate within conventional unobscured AGN frameworks \citep[e.g.][]{Kocevski25, inayoshi2025little}. 

The high abundance of LRDs implies that they are a common phase of \YZ{black hole} (BH) growth in the early Universe. Hundreds of LRD candidates have been identified in relatively modest JWST survey areas \citep[e.g.][]{akins25, labbe25, hviding25, Matthee24}.  At $z > 4$, the number density of LRDs exceeds the faint-end extrapolation of luminous quasars by one to two orders of magnitude\citep{inayoshi2025little}. The properties and abundance of LRDs have motivated a variety of theoretical models, from super-Eddington accretion to optically thick BH atmospheres, tying the LRD phenomenon to rapid BH mass assembly in the early Universe, although models with extreme star clusters remain an alternative \citep[e.g.][]{inayoshi25b, Naidu25, Wang26, Rusakov26}. 

Current observations paint a suggestive but incomplete evolutionary picture. The LRD number density peaks around $z \sim 5$–6 and declines towards lower redshifts. By $z \sim 2$–3, the number density falls by roughly an order of magnitude relative to its peak \citep{Ma25}. 
In the local Universe, only three LRDs, with properties that fully match those of JWST-discovered ones, have been found at $z \sim 0.1$–0.2 from millions of spectra in SDSS DR17 \citep{Lin26}. Recent efforts using DESI further expand the sample at $z < 0.9$ \citep{Lin26b}. Beyond that, Euclid has identified a large sample of photometric LRD candidates at $0.33 < z < 3.6$ \citep{Euclid26}, while a spectroscopic search using VIPERS has identified 14 LRD-like sources at $0.5 < z < 1.75$ \citep{Lisiecki26}.  Nevertheless, the LRD population remains poorly characterized at $0.5 < z < 2$, leaving a substantial gap in our understanding of its evolution from high redshifts to the local Universe. 

The Roman High-Latitude Wide-Area Survey (HLWAS) is uniquely positioned to fill the $z=0.5-2$ gap. Although JWST offers unparalleled depth, its deep-field surveys cover relatively small areas, yielding few intermediate-redshift LRDs for robust demographic studies \citep{Kocevski25,Wang26,Kapoor26}. At lower redshift, wide-area spectroscopic surveys such as SDSS \citep{Lin26} and DESI \citep{Lin26b,Park26} have uncovered a handful of LRDs,  but lack the depth and wavelength coverage to reach beyond $z\gtrsim1$. Deep ground-based imaging surveys such as HSC push to $z \sim 1.7$–3.7 \citep{Ma25}, but the survey volume is still limited. They also lack the spatial resolution to confirm compactness and require intensive spectroscopic follow-up to verify redshifts and broad-line signatures.

On 2026 December 8, the first commissioning data from the Nancy Grace Roman Space Telescope (Roman) were made publicly available. The released datasets consist of deep multiband imaging and slitless spectroscopic observations of extragalactic fields. 
Among the released commissioning datasets, we focus on the \YZ{J269+65} field in the Euclid Deep Field North (EDF-N). With \YZ{a grism footprint of 0.97~deg$^2$, near-infrared imaging depths of $\geq24.7$~AB~mag}, and spectroscopic sensitivity reaching depths comparable to \YZ{the} HLWAS Deep tier, this field provides a suitable dataset for a pilot search for LRDs at intermediate redshifts.
Although primarily obtained for instrument calibration, these observations 
offer an early demonstration of Roman's potential to identify and characterize such sources.

In this Letter, we report the discovery of an LRD at $z=1.0305$, RomanXYZ-J269-LRD1 (hereafter J269-LRD1), identified in a pilot search for LRDs using Roman commissioning data. This Letter is structured as follows. In Section~\ref{sec:data}, we describe the Roman commissioning and ancillary data, as well as our source selection procedure. In Section~\ref{sec:result}, we present the observational properties of J269-LRD1, including its spectral energy distribution, spectroscopic properties, and compact morphology. In Section 4, we discuss the observational evidence for its LRD classification, provide an estimate of the number density of LRDs at \YZ{$0.59<z<1.86$}, and explore the prospects for finding LRDs with Roman. We summarize our findings in Section 5.


\section{Data and Source Selection}\label{sec:data}

\subsection{Roman Commissioning Data}


In this work, we use Roman Wide Field Instrument (WFI) commissioning observations of the \YZ{J269+65} field in the EDF-N, near the North Ecliptic Pole. \YZ{The grism observations were obtained between 2026 October 14 and 30 under commissioning programs 1012 and 1033 and cover 0.97~deg$^2$. They comprise} 78 G150 exposures with a \YZ{total} exposure time of 20,853 s (5.8 hr). \YZ{The direct images in seven filters come from programs 1012 (F106, F158, F184), 1015 (F087, F129, F158), 1028, 1033 and 1034 (F146), 1042 (F062, F146, F184), and 1096 (F184), obtained between 2026 October 1 and December 6. At the position of J269-LRD1, the mosaics combine one exposure each in F062, F087, F106, and F129, two in F158 and F184, and ten in F146.} The grism observations were obtained at two roll angles separated by approximately $7^\circ$. The central 0.41 deg$^2$ of the field reaches a median grism integration time of 9.2 ks, compared to 2.7 ks in the outer region.

 \XL{We use the imaging and spectroscopic products processed with the RomanXYZ pipeline (Zhu et al., in preparation). Full details of the data reduction are presented therein; here, we briefly summarize the procedure.}  RomanXYZ starts from the mission-calibrated Level 2 count-rate images produced by \texttt{romancal} v1.2.0\YZ{. This work uses the RomanXYZ data release v1.0p. The direct images are aligned to Gaia DR3 \citep{Gaia23} and combined into mosaics in each filter. Sources are detected on an inverse-variance-weighted stack of the seven filters, and fluxes are measured in each filter in Kron apertures defined on the stack and corrected to total fluxes with a size-dependent aperture correction.} The imaging data reach typical $5\sigma$ point-source depths of approximately 25.2 AB mag in F106 and F158, 24.7 AB mag in F184, and up to 27.0 AB mag in F146. 

The G150 grism covers a wavelength range of 0.97--1.92 $\mu$m with a resolving power of $R\simeq460(\lambda/1\,\mu{\mathrm{m}})$. The RomanXYZ pipeline \YZ{refits the trace model to field stars, calibrates the fluxes with the in-flight sensitivity measured from standard stars (calibration program 1013), models the contamination from all neighbors in orders 0--2, and performs} spectral extraction, emission-line identification, and redshift determination. It produces emission-line and broad-line candidate catalogs, which we use for our LRD search. In the deep central region, the observations reach a median formal $5\sigma$ H$\alpha$ line-flux sensitivity of $3.8\times10^{-17}$ erg s$^{-1}$ cm$^{-2}$, comparable to the design depth of the HLWAS Deep tier \citep{ROTAC25}. 


\subsection{Ancillary Data} \label{sec:ancillary}

To complement the Roman observations, we compile multiwavelength photometry from Subaru/HSC, Euclid, WISE, Spitzer/IRAC, and AKARI/IRC, together with near-infrared spectroscopy from SPHEREx, to characterize the SED of J269-LRD1. 
In the X-ray regime, J269-LRD1 falls outside the existing XMM-Newton coverage. 

Optical photometry is from the Hawaii eROSITA Ecliptic Pole Survey (HEROES; \citealt{Taylor23}), a Subaru Hyper Suprime-Cam survey of 44 deg$^2$ around the North Ecliptic Pole in g, r, i, z, y, NB816, and NB921. 
\YZ{We adopt the Kron fluxes from the HEROES catalog, matched to the RomanXYZ positions within 0\farcs3.} 

J269-LRD1 is covered by Euclid DR1 within the Euclid Deep Field North in the $I_{\rm E}$, $Y_{\rm E}$, $J_{\rm E}$, and $H_{\rm E}$ bands \citep{Euclid26b}. 
\YZ{We adopt the $I_{\rm E}$ fluxes in apertures of twice the PSF FWHM and the $Y_{\rm E}$, $J_{\rm E}$, and $H_{\rm E}$ template-fit fluxes from the DR1 MER catalog of the deep field, matched within 0\farcs3.}  


\XL{We adopt W1--W4 profile-fit photometry from the AllWISE Source Catalog \citep{Wright10, Cutri14}, the AKARI/IRC N4 ($4~\mu$m) flux from the NEP-Wide AKARI--HSC band-merged catalog \citep{Kim12, Kim21}, and Spitzer/IRAC 3.6, 4.5, 5.8, and 8.0~$\mu$m fluxes from the Cosmic Dawn Survey \citep{Euclid22}. }

\XL{J269-LRD1 lies in the northern deep field of SPHEREx, covering 0.75--5.0~$\mu$m across 102 spectral channels \citep{Bock26}. We use a customized workflow to extract its spectrum from 29,104 calibrated Level 2 images (DR1 and QR3; 2025 April 24--2026 October 25 UTC), comprising 28,221 deep-field and 883 all-sky exposures totaling 5.4--13.8~hr (median 8.9~hr) per channel. We subtracted the supplied zodiacal-light model and estimated the local background in a $93''\times93''$ region centered on J269-LRD1, masking the target and bright Euclid sources. We jointly extracted the spectra of the target and neighboring sources within $50\arcsec$ using inverse-variance-weighted forced PSF photometry. Independent \textit{Spitzer}/IRAC photometry was used to constrain the flux of the nearest IRAC-detected neighbor, located $5\farcs48$ north of the target. We estimated spectral uncertainties using a 14-day block jackknife and propagated the measurement, background-subtraction, and flux-calibration uncertainties.} We exclude the SPHEREx measurements at shorter wavelengths due to their low S/N ($<2$).


\subsection{Source Selection}

We search for LRDs based on their three defining observational characteristics: (1) broad emission lines, (2) a V-shaped rest-frame UV--optical SED characterized by a blue UV continuum and a red optical continuum, and (3) compact morphology in the rest-frame optical.

We start with a parent sample of 295 broad-line candidates identified by the RomanXYZ pipeline (Zhu et al., in preparation), requiring the line width from $1000$~km~s$^{-1}$ to $5000$~km~s$^{-1}$. For H$\alpha$, the detectable broad line ranges from $z\sim0.59$ to $1.86$. For each source, we combine the Roman photometry with the available ancillary photometry described in Section~\ref{sec:ancillary} to construct its multiwavelength SED. Following \citet{Kocevski25}, we fit the rest-frame UV and optical continua with power laws ($f_\lambda \propto \lambda^\beta$) and adopt the selection criteria of $\beta_{\rm UV} < -0.37$ and $\beta_{\rm opt} > 0$. Among the 295 sources in the parent sample, 219 have sufficient photometric coverage to measure both continuum slopes. To account for uncertainties in the photometry and continuum slope measurements, we also retain sources close to the selection boundaries. This results in a sample of 13 candidates for visual inspection.

After visually inspecting their SEDs and spectra, we identify only one source, J269-LRD1 at $z=1.0305$, which satisfies the LRD criteria (See Section~\ref{sec:lrd_evidence}). 
To validate this SED, we compare the SED with the contamination-subtracted Roman spectra, which show good agreement with the broadband photometry and continuum slope. We further verify the compact morphology of the source in the Roman and \YZ{Euclid} images. The resulting SED and morphological measurements are presented in Figures~\ref{fig:sed} and \ref{fig:profiles}, respectively. All of the remaining 12 sources exhibit blue optical power-law continua consistent with those of typical unobscured AGNs. 


\section{Observational Properties} \label{sec:result}

\subsection{Spectral Energy Distribution}

\begin{figure*}[htbp!]
\centering
\includegraphics[width=\textwidth]{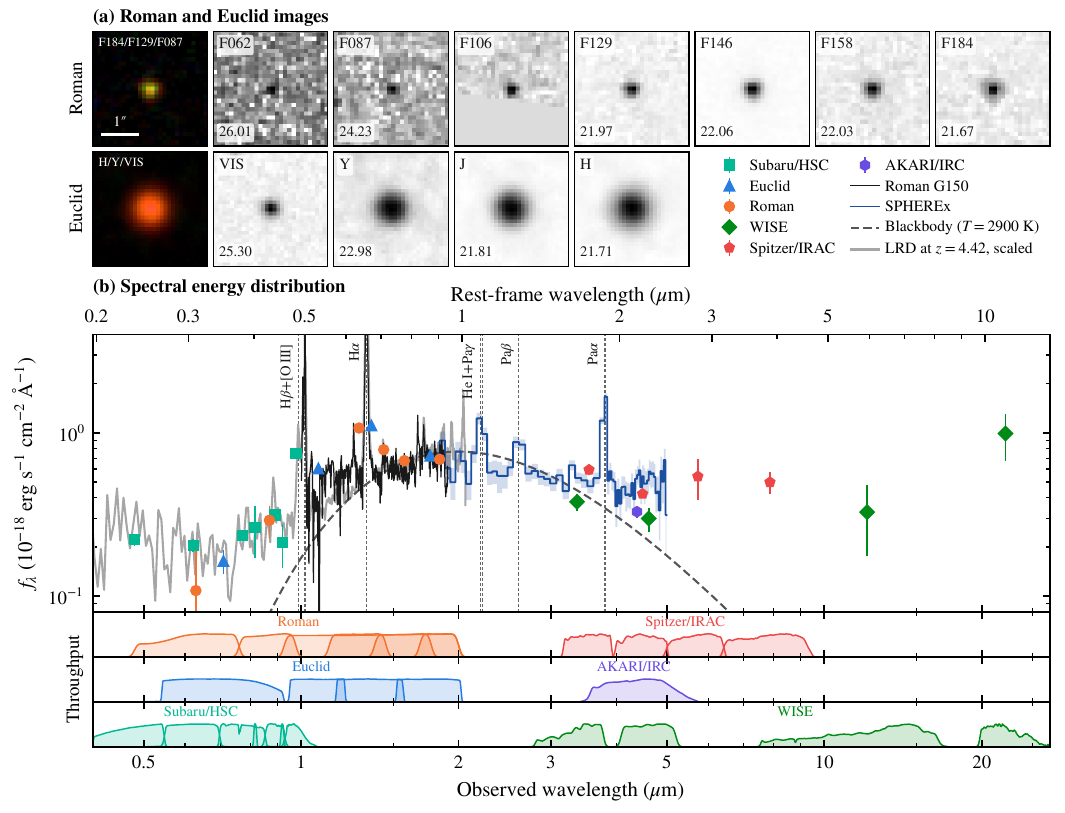}
\caption{Images and spectral energy distribution (SED) of J269-LRD1 at $z=1.0305$. 
(a) $3\arcsec\times3\arcsec$ cutouts from Roman/WFI (top) and Euclid (bottom) on an asinh scale. The first panel of each row is a color composite (red/green/blue: F184/F129/F087 for Roman, $H$/$Y$/VIS for Euclid). The gray area in F106 has no coverage. The AB magnitudes are indicated where available.
(b) Observed SED. Symbols are the photometry from Subaru/HSC, Euclid, Roman, WISE, Spitzer/IRAC, and AKARI/IRC with $1\sigma$ errors. WISE W3 and W4 fluxes are affected by persistence artifacts. The black line is the Roman G150 spectrum, and the blue histogram is the SPHEREx spectrum at 1.8--5\,\micron\ with its $1\sigma$ uncertainty (shading). The dashed gray curve is a blackbody with $T\approx2900$\,K fitted to the line-free bands at rest-frame 0.4--2\,\micron. The solid gray curve is the JWST/NIRSpec PRISM spectrum of an LRD at $z=4.42$ \citep{Shen24,Stone26}, shifted to $z=1.0305$ and scaled to the photometry. Vertical dashed lines mark visible emission lines; the top axis gives the rest-frame wavelength. The bottom rows show the normalized throughput curves of the bands.}
\label{fig:sed}
\end{figure*}

Figure~\ref{fig:sed} presents the multiwavelength images and SED of J269-LRD1. Figure~\ref{fig:sed}(a) shows the central $3\arcsec\times3\arcsec$ regions of the Roman and Euclid images. 
We also show the contamination-subtracted Roman G150 spectrum, binned by three spectral pixels, and the SPHEREx spectrum at observed wavelengths of 1.8--5.0\,\micron. \YZ{The} target shows no significant variability in CFHT/MegaCam (u,r), Pan-STARRS (grizy), or WISE/NEOWISE (W1, W2) on timescales ranging from months to over a decade, although the constraints are limited by photometric uncertainties.

As shown in Figure~\ref{fig:sed}(b), J269-LRD1 exhibits a V-shaped rest-frame UV--optical SED, with a blue UV continuum ($\beta_{\rm UV}=-0.61\pm0.43$) and a red optical continuum ($\beta_{\rm opt}=+1.48\pm 0.13$). The Roman G150 spectrum is broadly consistent with the broadband photometry. For comparison, we show the JWST/NIRSpec PRISM spectrum of a $z=4.42$ LRD, NEXUS 2314  \citep{Shen24,Stone26}, shifted to the redshift of J269-LRD1 and scaled to its photometry based on synthetic photometry of the template. The similarity between their UV--optical continuum shapes is consistent with the LRD classification of J269-LRD1. \YZ{We measure $\log\,\lambda L_{5100\,\text{\AA}} = 43.35 \pm 0.02 \,\mathrm{erg\,s^{-1}}$ from the best-fit optical power law at rest-frame 5100\,\AA.} We note that the error is fitting error and does not include systematics. \YZ{The contamination-subtracted G150 spectrum at rest-frame 5060--5140\,\AA\ gives a consistent value, although the contamination model accounts for about 86\% of the total grism flux at these wavelengths.} \YL{We thus do not perform measurements solely from the grism continuum.}

Motivated by the blackbody-like optical-to-near-IR continua observed in many LRDs \citep[e.g.][]{Lin26,Lin26b}, we fit the broadband photometry of J269-LRD1 with a single-temperature blackbody. We use 6 photometric bands and 24 SPHEREx channels within the rest-frame wavelength range of 0.4--2.0\,\micron, excluding low S/N bands and bands affected by strong emission lines, including H$\beta$+[O~III], H$\alpha$, He~I+Pa$\gamma$, Pa$\beta$, and Pa$\alpha$. Fitting the temperature and normalization to these measurements yields a temperature of $T_{\rm BB}=2948\pm102$~K.

\XL{At rest-frame wavelengths $\approx 2$--10\,\micron, the SPHEREx spectrum, Spitzer/IRAC, and WISE photometry show a clear excess above the long-wavelength tail of the blackbody model. The excess is consistent with thermal dust emission with characteristic temperatures of 300–1500 K.   Similar infrared excesses have also been reported in individual
JWST-discovered LRDs \citep{Juodzbalis2024, Catone2026},
in WISE observations of low-redshift LRDs \citep{Lin26, Lin26b}, and in
stacked JWST/MIRI photometry of high-$z$ LRDs \citep{PerezGonzalez2026, RamosAlmeida2026, Ji2026MIR}, indicating dust emission in LRDs across a broad range of redshifts.  In contrast, some LRDs show little evidence for infrared dust emission \citep[e.g.,][]{deGraaff2025}. These observations suggest diversity in the strength of dust emission among LRDs.}


\subsection{Spectroscopic Properties}

\begin{figure*}[htbp!]
\centering
\includegraphics[width=\textwidth]{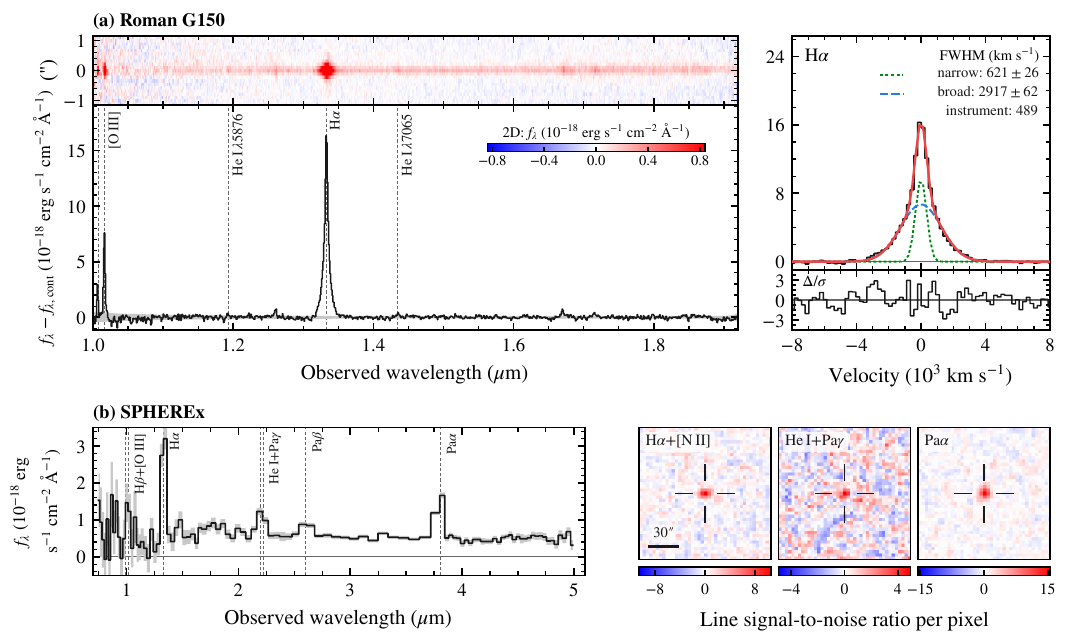}
\caption{Spectra of J269-LRD1.
(a) Roman G150 grism spectrum. 
Top left: two-dimensional spectrum after subtraction of the contamination model (color bar in the panel below). Bottom left: contamination-and-continuum-subtracted one-dimensional spectrum with its $\pm1\sigma$ uncertainty (gray band); dashed lines mark [O\,{\sc iii}]\,$\lambda\lambda4959,5007$, He\,{\sc i}\,$\lambda5876$, H$\alpha$, and He\,{\sc i}\,$\lambda7065$ at $z=1.0305$. 
Right: zoomed H$\alpha$ profile (black histogram, same flux units) and the best-fit model (red), the sum of a narrow (green dotted) and a broad (blue dashed) Gaussian convolved with the instrumental profile (FWHM $=489$\,km\,s$^{-1}$). The FWHMs listed in the panel are intrinsic and their errors are fitting \YZ{errors}. The lower panel shows the residuals in units of the uncertainty.
(b) SPHEREx spectrum. Left: spectrum (black) with its $\pm1\sigma$ uncertainty (gray); dashed lines mark H$\beta$+[O\,{\sc iii}], H$\alpha$, He\,{\sc i}+Pa$\gamma$, Pa$\beta$, and Pa$\alpha$.
Right: continuum-subtracted line maps from the SPHEREx spectral cube, $2\arcmin$ on a side with north up and east to the left: the mean of the two channels nearest to H$\alpha$+[N\,{\sc ii}], He\,{\sc i}+Pa$\gamma$, or Pa$\alpha$, minus the continuum interpolated between the adjacent line-free channels. The maps are in units of signal-to-noise ratio per $3\farcs1$ pixel; the crosshairs mark the source, which is detected at a ratio of 10.6, 5.0, and 15.5, respectively.
}
\label{fig:spectra}
\end{figure*}

Figure~\ref{fig:spectra}(a) presents the Roman G150 spectrum of J269-LRD1 combined from 63 exposures. We subtract the contamination model from both the two-dimensional and one-dimensional spectra, and estimate the underlying continuum of the latter using a running median with a window of 0.10\,\micron, masking regions within $\pm6000$~km~s$^{-1}$ of the emission lines. 

 The most prominent feature in the G150 spectrum is the broad H$\alpha$ emission line. We fit the H$\alpha$ profile within $\pm8000$~km~s$^{-1}$ using two Gaussian components sharing a common centroid and a linear continuum. 
 Both Gaussian components are convolved with the instrumental profile, adopting a resolving power of $R=460(\lambda/1\,\micron)$, corresponding to an instrumental FWHM of 489~km~s$^{-1}$ at the observed wavelength of H$\alpha$ (Zhu et al., in preparation). The best-fit model yields intrinsic FWHMs of $621\pm26$ and $2917\pm62$~km~s$^{-1}$ for the narrow and broad components, respectively.
 The presence of the broad H$\alpha$ emission is a defining spectroscopic characteristics of LRDs. 
We also detect [O\,{\sc iii}] emission near the blue edge of the G150 wavelength coverage, with $\log(L_{\rm [O\,III]\,\lambda5007}/{\rm erg\,s^{-1}})=42.13\pm0.02$. H$\beta$ emission line falls off the grism spectral coverage. 

The SPHEREx spectrum (Figure~\ref{fig:spectra}b) extends the spectroscopic coverage to 5~$\mu$m, revealing additional emission-line features, including He\,{\sc i}+Pa$\gamma$, Pa$\beta$, and Pa$\alpha$. 
As shown in Figure~\ref{fig:spectra}(b), the H$\alpha$+[N\,{\sc ii}], He\,{\sc i}+Pa$\gamma$, and Pa$\alpha$ emission lines are clearly detected at the position of J269-LRD1, with per-pixel S/N values of 10.6, 5.0, and 15.5, respectively. These detections independently confirm the presence of strong hydrogen and helium emission in J269-LRD1. 

\subsection{Compact Morphology} \label{sec:profile}

To investigate the compactness of J269-LRD1, we compare its radial surface-brightness profiles with empirical PSF profiles constructed from nearby stars in all seven Roman/WFI filters. For each filter, we select six isolated and unsaturated Gaia stars, with Gaia $G$ magnitudes ranging from 18.6 to 20.7 mag and fluxes 17--104 times those of J269-LRD1. \YZ{We measure their profiles on the same RomanXYZ mosaics as for J269-LRD1.} For both the target and the stars, we estimate the local background using the sigma-clipped median within an annulus of $2\farcs0$--$2\farcs8$, determine the flux-weighted centroid iteratively, and measure the radial surface-brightness profiles in concentric annuli with a width of one \YZ{$0\farcs1075$} pixel within $0\farcs44$ and logarithmically increasing widths at larger radii. We normalize each stellar profile by its integrated flux within $0\farcs5$ and construct a median stellar profile, with the 16th--84th percentile range representing the variation among the stars. The profile of J269-LRD1 is then scaled to the median stellar profile through a weighted least-squares fit within $0\farcs3$.

\begin{figure}[htbp!]
\centering
\includegraphics[width=\linewidth]{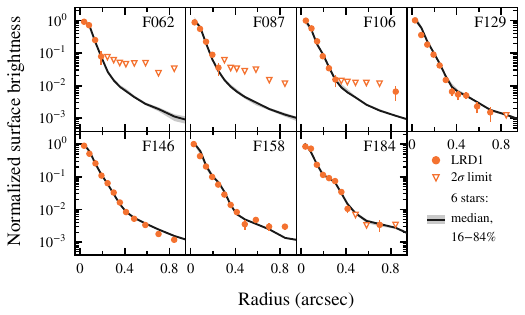}
\caption{Radial surface-brightness profiles of J269-LRD1 (LRD1; orange circles with $1\sigma$ errors) in the seven Roman/WFI filters, compared with the median profile of six Gaia stars in each filter observed in the same visits (black line with gray range). Open triangles are $2\sigma$ upper limits. Each stellar profile is normalized to its flux within $0\farcs5$, the source profile is scaled to the stellar profile within $0\farcs3$, and all profiles are divided by the central value of the stellar profile. The source follows the stellar profile in every filter and is thus unresolved at the resolution of WFI (FWHM $\approx0\farcs2$).
}
\label{fig:profiles}
\end{figure}

As shown in Figure~\ref{fig:sed}(a) and Figure~\ref{fig:profiles}, the radial surface-brightness profiles of J269-LRD1 are consistent with the empirical PSF profiles in all seven filters. The measured FWHMs range from $0\farcs14$ to $0\farcs24$, comparable to those of the stellar profiles ($0\farcs19$--$0\farcs21$). We find no robust evidence for spatially extended emission in any of the Roman bands. This indicates that J269-LRD1 is unresolved at the spatial resolution of Roman/WFI 
\YZ{(FWHM $\approx0\farcs2$, or 1.7~kpc at $z=1.0305$, across rest-frame 0.31--0.91~$\mu$m from F062 to F184)}. 

\section{Discussion}

\subsection{Evidence for a Little Red Dot at \texorpdfstring{$z=1.0305$}{z=1.0305}} \label{sec:lrd_evidence}


J269-LRD1 exhibits all three defining observational characteristics of LRDs: broad Balmer emission, a V-shaped rest-frame UV--optical SED, and compact morphology \citep{Matthee24,Greene24,Kocevski25,Lin26,Lin26b}. As summarized in Table~\ref{tab:properties}, its UV and optical continuum slopes, $\beta_{\rm UV}=-0.6\pm0.4$ and $\beta_{\rm opt}=1.48\pm0.13$, satisfy the commonly adopted photometric selection criteria for LRDs. Its UV--optical SED closely resembles that of the representative high-redshift LRD shown in Figure~\ref{fig:sed}. The broad H$\alpha$ emission has an intrinsic FWHM of $2917\pm62$~km~s$^{-1}$, comparable to those observed in JWST-discovered LRDs. Furthermore, J269-LRD1 remains spatially unresolved in all seven Roman filters, consistent with the compact morphology characteristic of LRDs across a wide redshift range.

Beyond these defining characteristics, the emission-line and continuum luminosities of J269-LRD1 are broadly consistent with those of previously identified LRDs at both low and high redshifts. In particular, the empirical relation between the broad H$\alpha$ luminosity and $L_{5100}$ for low-redshift LRDs \citep{Lin26b} predicts $\log(L_{{\rm H}\alpha,{\rm broad}}/{\rm erg\,s^{-1}})=42.64$ given our measured $L_{5100}$, which is only 0.11~dex below the measured value of $42.747\pm0.008$. Similarly, the empirical relations between the total H$\alpha$ luminosity and $L_{5100}$ and $L_{\rm BB}$ established for JWST-discovered LRDs \citep{deGraaff26} predict $\log(L_{{\rm H}\alpha,{\rm total}}/{\rm erg\,s^{-1}})$ of 42.65 and 42.95, within 0.24 and 0.06~dex of our measured value, respectively. The characteristic blackbody temperature of J269-LRD1, $T_{\rm BB}=2948\pm102$~K, and the corresponding rest-frame peak wavelength of $0.98\pm0.03$\,\micron\ place it at the cool end of the JWST LRD population, consistent with the cooler LRDs identified at $z\sim2$ \citep{Wang26} and at lower redshifts ($T_{\rm BB}\sim2000$--4700~K; \citealt{Lin26b}). These similarities across a wide redshift range, together with its defining observational characteristics, support the LRD classification of J269-LRD1.

\begin{deluxetable}{
    @{}p{0.6\linewidth}
    >{\centering\arraybackslash}p{\dimexpr0.4\linewidth-2\tabcolsep\relax}@{}
}
\tablecaption{J269-LRD1 Measured Properties\label{tab:properties}}
\tablehead{\colhead{Quantity} & \colhead{Value}}
\startdata
R.A. (J2000, deg) & $269.223852$ \\
Decl. (J2000, deg) & $+65.284514$ \\
$z$ (H$\alpha$) & $1.03052 \pm 0.00003$ \\
$m_{\mathrm{F146}}$ (AB mag) & $22.062 \pm 0.005$ \\
$\log\,[\lambda L_{\lambda}(5100\,\text{\AA})/\mathrm{erg\,s^{-1}}]$ & $43.350 \pm 0.020$ \\
$\log\,(L_{\mathrm{BB}}/\mathrm{erg\,s^{-1}})$ & $44.141 \pm 0.021$ \\
\cutinhead{Emission lines}
FWHM$_{\mathrm{H}\alpha,\,\mathrm{broad}}$ (km\,s$^{-1}$) & $2917 \pm 62$ \\
FWHM$_{\mathrm{H}\alpha,\,\mathrm{narrow}}$ (km\,s$^{-1}$) & $621 \pm 26$ \\
$\log\,(L_{\mathrm{H}\alpha,\,\mathrm{broad}}/\mathrm{erg\,s^{-1}})$ & $42.747 \pm 0.008$ \\
$\log\,(L_{\mathrm{H}\alpha,\,\mathrm{narrow}}/\mathrm{erg\,s^{-1}})$ & $42.342 \pm 0.017$ \\
$\log\,(L_{\mathrm{H}\alpha,\,\mathrm{total}}/\mathrm{erg\,s^{-1}})$ & $42.891 \pm 0.004$ \\
$\log\,(L_{\mathrm{[O\,III]}\,\lambda5007}/\mathrm{erg\,s^{-1}})$ & $42.133 \pm 0.022$ \\
\cutinhead{Continuum}
$\beta_{\mathrm{UV}}$ & $-0.6 \pm 0.4$ \\
$\beta_{\mathrm{opt}}$ & $1.48 \pm 0.13$ \\
$T_{\mathrm{BB}}$ (K) & $2948 \pm 102$ \\
$\lambda_{\mathrm{peak}}$ ($\mu$m) & $0.98 \pm 0.03$ \\
\enddata
\tablecomments{$m_{\mathrm{F146}}$ is the magnitude of the source in Roman F146 (RomanXYZ v1.0p Kron flux, corrected to the total), with its formal error. Luminosities use a luminosity distance of 7047 Mpc (Planck18, \citealt{Planck18}). The errors of the redshift and of the line widths and fluxes are those of the fits. The H$\alpha$ widths are corrected for the instrumental profile. $\lambda L_{\lambda}(5100\,\text{\AA})$ is read from the power law fitted to the bands at rest 0.3645--0.8\,$\mu$m. [O\,III]\,$\lambda5007$ is fitted together with $\lambda4959$ at 1/2.98 of its flux. The slopes are those of $f_{\lambda}\propto\lambda^{\beta}$ in the bands at rest 0.15--0.3645\,$\mu$m (HSC G, HSC R, Roman F062, Euclid VIS) and 0.3645--0.8\,$\mu$m (HSC I, HSC NB816, HSC Z, HSC NB921, Roman F158). $T_{\mathrm{BB}}$ and $L_{\mathrm{BB}}$ are the temperature and the integral of the blackbody fitted to the bands at rest 0.4--2\,$\mu$m and to 24 SPHEREx channels without strong lines at rest 1.0--2.0\,$\mu$m; $\lambda_{\mathrm{peak}}$ is the rest-frame peak of its $f_{\lambda}$.}
\end{deluxetable}

\subsection{Number Density of LRDs}

\begin{figure}[htbp!]
\centering
\includegraphics[width=\linewidth]{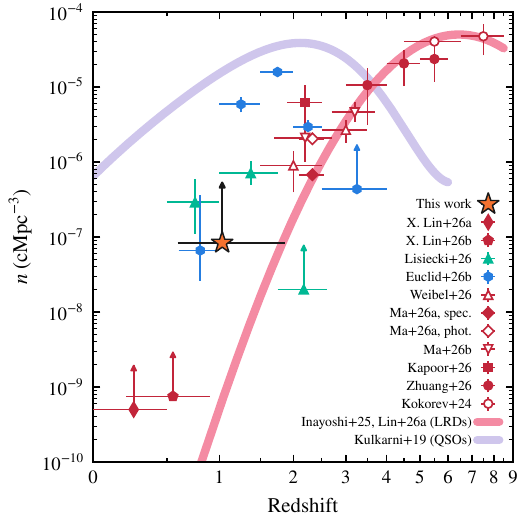}
\caption{Comoving number density of LRDs as a function of redshift. The orange star is the lower limit from this work, $n>1/V_{\rm max}=8.4\times10^{-8}$\,cMpc$^{-3}$, for one source in the 0.97\,deg$^2$ search area over $0.59<z<1.86$ covered by H$\alpha$. Other symbols are literature values from \citet{Lin26,Lin26b}, \citet{Weibel26}, \citet[][spectroscopic and photometric samples]{Ma26}, \citet{Ma25}, \citet{Kapoor26}, \citet{Zhuang26}, \citet{Kokorev24}, \citet{Lisiecki26} and \citet{Euclid26lrd}, the latter summed over the tabulated bins of their UV luminosity function.
Bars show the redshift bins and arrows denote lower limits. The thick pink curve is the functional form of \citet{inayoshi2025little} applying the modification of \citet{Lin26}. The thick purple curve is the number density of quasars from \citet{Kulkarni19}. The redshift axis is linear in $\log(1+z)$.
}
\label{fig:density}
\end{figure}

We place J269-LRD1 in the context of the cosmic evolution of the LRD population by estimating its comoving number density. Our search for broad-line emitters covers the $0.97$~deg$^2$ Roman commissioning field (Zhu et al., in preparation), over the redshift range $0.59<z<1.86$ within which H$\alpha$ falls in the G150 wavelength coverage. Given the high S/N ($\sim470$) of H$\alpha$ in J269-LRD1, we conservatively adopt the comoving volume of the entire search window as its maximum accessible volume, $V_{\rm max}=1.2\times10^{7}$~cMpc$^3$. The identification of one LRD within this volume yields a number density estimate of $1/V_{\rm max}=8.4\times10^{-8}$~cMpc$^{-3}$ (Figure~\ref{fig:density}).

We caution that our current selection is likely incomplete. Although the central region of the commissioning field reaches a line-flux sensitivity comparable to the design depth of the HLWAS Deep tier, the depth is not uniform across the field, and the detection of emission lines does not necessarily allow reliable identification of their broad components. Our detected LRD candidate falls within the highest-luminosity bin of the LRD luminosity function. Less luminous LRDs are likely missed by our selection because of the limited spectral resolution (\YZ{$R\approx480$--870}) and insufficient S/N to identify their broad emission lines. Machine-learning-based pre-selection could also yield higher recall and help discover more objects (e.g. Ding et al., in preparation). Since our search starts from a sample of broad-line candidates, we have not explored whether photometry alone is sufficient to robustly select fainter LRD candidates. Photometric calibration uncertainties may further reduce our selection completeness. For example, if the Roman near-IR flux densities are systematically underestimated by an amount corresponding to $\sim0.5$~mag relative to the Subaru/HSC optical photometry, the characteristic V-shaped SED of an LRD could be weakened, making it resemble a blue power-law continuum. Improved calibration in future Roman data releases may enable the identification of additional LRD candidates in the same field. We thus consider our estimate a conservative lower limit on the LRD number density.

As shown in Figure~\ref{fig:density}, our lower limit falls between those obtained from searches for local LRDs \citep{Lin26,Lin26b} and the spectroscopically calibrated number density at cosmic noon \citep{Ma26}, being approximately two orders of magnitude higher than the former and a factor of eight below the latter at $z\sim2.3$. Our result is consistent with the general trend of declining LRD abundance from $z\sim4$--8 toward the local Universe \citep{Kokorev24,Zhuang26,Kapoor26,Weibel26,Ma26,Ma25}, in contrast to conventional quasars whose number density peaks around cosmic noon \citep{Kulkarni19}. However, our lower limit exceeds the number density predicted by the log-normal evolutionary model \citep{inayoshi2025little,Lin26}.
Higher number densities of LRD-like sources at similar redshifts have also been reported based on VIPERS spectroscopy and Euclid photometry \citep{Lisiecki26,Euclid26lrd}, although differences in LRD definitions, selection criteria, and luminosity ranges complicate direct comparisons.



\subsection{Prospects for Finding LRDs with Roman}

The discovery of an LRD at $z\sim1$ in less than one square degree of Roman commissioning data demonstrates the potential of Roman to find more LRD-like objects at intermediate redshifts. As these observations were obtained during commissioning, the instrumental response, PSF, and pointing stability may vary across epochs. Improved calibration, deeper imaging, and spectroscopic observations at multiple dispersion directions in the HLWAS are expected to improve the completeness and purity of LRD selection. The much larger area of the HLWAS will further enable us to extend this pilot search to a systematic census of LRDs at intermediate redshifts.


To estimate the expected LRD yield of the HLWAS, we anchor our predictions to the luminosity function and number density measured by \citet{Ma25} at $z\sim1.7$--2.7. To bracket the uncertainty at lower redshifts, we consider two models: a fiducial model that extrapolates the \citet{Ma25} trend as a power law in comoving number density, and a minimal model that interpolates to the local density from \citet{Lin26b}. Applying these models to the survey volume and depth, we expect approximately 15--166 LRD candidates with spectroscopic redshifts in the Deep tier, including 4--58 sources for which the broad H$\alpha$ component can be identified at S/N $>15$. Assuming a Medium-tier coverage of 400~deg$^2$ within the first two years of Roman science operations, we expect an additional 81--1,212 candidates with spectroscopic redshifts, including 22--343 sources with identifiable broad H$\alpha$ emission at S/N $>15$. The completed Medium tier is expected to yield several hundred to several thousand LRD candidates with spectroscopic redshifts.

Roman is particularly well suited for such a systematic search given its combination of sensitivity, spatial resolution, and survey area. Compared with Euclid, Roman provides deeper near-IR imaging at comparable exposure times ($\sim26.0$ versus $\sim24.5$~AB mag in approximately 300~s; \citealt{ROTAC25,Euclid25}), finer spatial sampling, and broader wavelength coverage for slitless spectroscopy. The combination of multiband imaging and spectroscopy enables efficient LRD selection and characterization while reducing the need for dedicated spectroscopic follow-up. These capabilities make Roman a powerful facility for establishing statistical samples of LRDs at intermediate redshifts and tracing their evolution from cosmic noon toward the local Universe.

\section{Summary}

In this Letter, we report the discovery of an LRD at $z=1.0305$, RomanXYZ-J269-LRD1, from the first Roman commissioning data release. Identified among 295 broad-line candidates in a $0.97$~deg$^2$ field, J269-LRD1 exhibits characteristic V-shaped UV--optical SED ($\beta_{\rm UV}=-0.6\pm0.4$ and $\beta_{\rm opt}=1.48\pm0.13$), broad H$\alpha$ emission (FWHM $=2917\pm62$~km~s$^{-1}$), and unresolved morphology in all seven Roman/WFI filters. Its broad H$\alpha$ luminosity follows the empirical $L_{{\rm H}\alpha,{\rm broad}}$--$L_{5100}$ relation of  LRDs. Complementary SPHEREx spectroscopy reveals additional hydrogen and helium emission lines.

The characteristic blackbody temperature of $2948\pm102$~K is consistent with those of cool low-redshift LRDs. However, excess emission on both sides of the blackbody suggests a more complex thermal structure, highlighting the diverse nature of LRDs at lower redshift. Future spectroscopic and X-ray observations will help test this scenario.

We estimate a conservative lower limit on the LRD number density of $8.4\times10^{-8}$~cMpc$^{-3}$ over $0.59<z<1.86$, broadly consistent with the declining LRD abundance toward the local Universe. 

Our discovery demonstrates Roman's potential for identifying LRDs at intermediate redshifts. We predict 15--166 LRD candidates with spectroscopic redshifts in the HLWAS Deep tier and several hundred to several thousand in the completed Medium tier. These samples will bridge the gap between the abundant high-redshift LRD population and their rare local counterparts, enabling statistical studies of their cosmic evolution and possible connection to conventional AGNs.